\documentclass[letterpaper]{article}
\usepackage[normalem]{ulem}
\usepackage[T1]{fontenc}
\usepackage{booktabs}
\usepackage{geometry}
\usepackage{setspace}

\usepackage[style = chem-acs]{biblatex}
\usepackage{graphicx}
\usepackage{float}
\newfloat{scheme}{htbp}{los}
\floatname{scheme}{Scheme}
\floatname{chart}{Chart}
\newfloat{graph}{htbp}{loh}

\usepackage{chemformula} 
\usepackage[version = 4]{mhchem} 

\usepackage[switch]{lineno}
\usepackage{authblk}
\author[1]{Amir  Rahmani}
\author[1]{Jakub S\k{e}k}
\author[4]{Maciej Dems}
\author[1,3]{Michał Matuszewski}
\affil[1]{Center for Quantum-Enabled Computing, Center for Theoretical Physics, Polish Academy of Sciences, Al. Lotnik\'{o}w 32/46, 02-668 Warsaw, Poland}
\affil[4]{Institute of Physics, Lodz University of Technology,
ul. W\'olcza\'nska 217/221, 93-005 \L\'od\'z, Poland}
\affil[3]{Institute of Physics, Polish Academy of Sciences, Al. Lotnik\'{o}w 32/46, 02-668 Warsaw, Poland}

\title{Quantum polaritonics with a single perovskite quantum dot in a microcavity
}

\begin{document}

\maketitle

\begin{abstract}
Interactions between single photons are highly sought in quantum optics. One way to make them interact is to couple them to excitons, which do interact, and thus to turn them into dressed photons, or polaritons. This route requires both a coupling strong enough to form the polaritons, and an interaction between them strong enough to be felt at the level of single quanta. We consider a single CsPbBr$_3$ perovskite quantum dot in a dielectric micropillar cavity, where the confinement of the photon by the cavity provides the coupling, and the confinement of the exciton by the dot the interaction. From the full three-dimensional modes of the structure we obtain, without any fitting parameter, a model of two interacting polariton modes. We show that, with state-of-the-art quantum dot parameters, the polariton blockade regime is reached, with strongly suppressed two- and multi-polariton detection events. Close to the two-polariton resonance, the same interaction also produces a two-polariton blockade, where two polaritons are bunched while a third one is blocked, whereas for a driving rate comparable to the polariton linewidth, it entangles the two polariton modes. This provides a realistic route to quantum polaritonics with single perovskite quantum dots, and thus to optical nonlinearities at the level of single quanta with fewer resources than with linear optics. 
\end{abstract}


\section{Introduction}\label{sec:intro}

Light typically interacts weakly with matter, as reflected in the small value of the fine-structure constant. As a result, photons are emitted individually and leave the system upon emission~\cite{FriskKockum2019}. In a cavity with sufficiently small losses, in contrast, a photon can return to the emitter within its coherence time. The coupling can then overcome the decay and the excitation exhibits oscillations between light and matter, which is known as the strong-coupling regime~\cite{Peter2005,Laussy2008}. This regime, first obtained with atoms~\cite{Kaluzny1983,Thompson1992}, has since been realized with semiconductor microcavities~\cite{Weisbuch1992,Houdre1994}, trapped ions~\cite{Takahashi2020}, superconducting and acoustic circuits~\cite{Wallraff2004,Moores2018}, mechanical oscillators~\cite{FriskKockum2019,Qin2024}, molecules and plasmons~\cite{Flick2018}, as well as quantum dots~\cite{Reithmaier2004,Yoshie2004,Peter2005}. It is usually identified in the spectrum, where the emission lines of the emitter and of the cavity do not cross at resonance but are separated by the so-called Rabi splitting~\cite{Peter2005,Laussy2008}. Such a splitting is, however, not in itself quantum, since two coupled classical oscillators also exhibit this behaviour~\cite{Zhu1990,Novotny2010}. The quantum regime requires, instead, nonclassical statistics, in which case the ladder of dressed states becomes anharmonic and the system behaves differently with one particle present and with two~\cite{Basov2025,Kala2024}. This is what makes strong coupling genuinely useful for quantum information processing~\cite{Schutz2020} and quantum simulation~\cite{Qin2024}.

The mixed states of light and matter that are formed in the strong-coupling regime are called polaritons, a notion introduced by Hopfield for bulk dielectrics~\cite{Basov2025}. They are bosonic quasiparticles, i.e., coherent superpositions of photons and of elementary excitations of the material~\cite{Basov2025,Sanvitto2016}. In semiconductor microcavities, the photon of the cavity can be strongly coupled to the exciton, a bound electron--hole pair, which gives rise to exciton--polaritons~\cite{Sanvitto2016,Yang2022}. These keep most of the properties of the photon while they experience the interactions of the exciton. With many polaritons, these interactions have led to condensation, superfluidity and quantized vortices~\cite{Sanvitto2016,Yang2022}, to low-threshold lasers~\cite{Deng2003} and optical switches~\cite{Amo2010}, and to platforms for quantum simulation~\cite{Basov2025,HerreraGonzalez2025}. Polaritons could also provide interactions between single photons, which free photons do not have~\cite{Chang2014}. Such a nonlinearity at the level of single quanta could replace the many ancillary modes and measurements that linear optical schemes for quantum computing require~\cite{Knill2001,Kok2007}. Nevertheless, the interaction between polaritons comes only from their excitonic part and remains small, so that nonlinear effects require many polaritons, in which case the quantum features usually disappear~\cite{Kala2024}. This is also what photon correlations show for microcavity polaritons, with bunching or Poissonian statistics and, so far, only a small antibunching~\cite{Sanvitto2016,Kala2024,Basov2025}.

A quantum regime of polaritons therefore requires that their interaction be felt already between a few of them, and not only between many. When this interaction exceeds the linewidth, one polariton may suppress the excitation  of a second one, which is known as polariton blockade~\cite{Verger2006}. With a weaker interaction, photon antibunching can still be obtained through the interference of two paths to the two-polariton state~\cite{Liew2010,Bamba2011,ZubizarretaCasalengua2020}, but this requires a fine tuning of the parameters and does not necessarily suppress the higher-order correlations~\cite{Flayac2017}. Stronger interaction can be obtained either with dipolar or Rydberg excitons, or by confining the excitons to a smaller volume~\cite{Basov2025,Kala2024,HerreraGonzalez2025,Rahmani2026}. Alternatively, one can start from a quantum dot, where the center-of-mass motion of the exciton is also confined, so that its states are discrete, as is the case for an atom~\cite{Laussy2008}. A large dot, or one with strong decoherence, does not, however, necessarily behave as a quantum emitter. Strong coupling of single dots has been obtained in micropillars, microdisks and photonic crystals~\cite{Reithmaier2004,Laussy2008,Peter2005,Yoshie2004,Hughes2004}, where the small oscillator strength of the dot requires high quality factors~\cite{Peter2005}. At room temperature, colloidal dots have reached strong coupling with plasmonic tips~\cite{Lee2024} and dielectric Fabry--P\'erot cavities, but with broad lines~\cite{Xu2026}. Perovskite quantum dots, in contrast, have a large oscillator strength in the regime of weak confinement~\cite{Zhu2024}. They are, therefore, natural candidates for the quantum regime of polaritons, which has, however, not been obtained with them so far~\cite{Said25,CagnonTrouche2026}.

Here, we propose a single perovskite quantum dot in a dielectric microcavity as a system for the quantum regime of strong coupling. Such dots have recently been studied experimentally~\cite{Zhu2024,Said25}, and their oscillator strength was found to increase with their size, which makes them one of the fastest single-photon emitters in the absence of a cavity~\cite{Zhu2024}. In our design, the dot is embedded in the cavity layer of a micropillar with a high quality factor and a small mode volume. Carefully chosen confinement of the photon in the cavity and of the exciton in the quantum dot, together with the large oscillator strength of the perovskite exciton, provides an interaction between polaritons stronger than their linewidth, which is the condition for the polariton blockade discussed above. We model the system by solving the Maxwell equations in three dimensions and the corresponding master equation, and predict, from the energies and profiles of the modes, that this regime is accessible. We study this regime through the polariton blockade, the correlation functions and the entanglement of the polaritons.

\section{Results and discussion}\label{sec:RD}

\subsection{Micropillar Characteristics}\label{sec:Micro}
\begin{figure*}[tbp]
	\centering
	\includegraphics[width=1\linewidth]{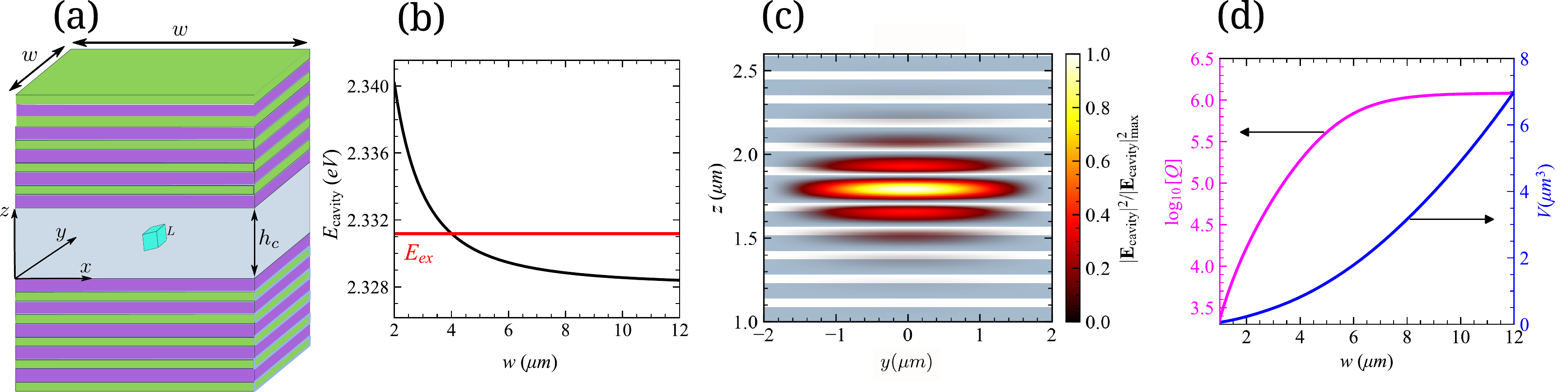}
	\caption{a: Schematic of our micropillar geometry, including the top and bottom DBRs and the cavity layer with 12 pairs in each DBR. Each DBR includes TiO$_2$/SiO$_2$ quarter-wave pairs and a polystyrene cavity layer of thickness $h_c$ is assumed in between. A quantum dot with edge length ($L$) is assumed to be at the center of the cavity layer. (b): Energy of a cavity mode in a micropillar without the quantum dot as a function of the micropillar edge length $w$. The horizontal red line indicates the exciton transition energy of the quantum dot, $E_{\rm ex}\approx 2.33\,$eV ($\lambda_{ex} \approx 531.85~\mathrm{nm}$). (c): Example of the mode profile corresponding to the energy of $E_{\rm ex}$  shown in panel (b), for the case $w=4~\mu\mathrm{m}$.(d) Mode quality factor (left axis) and mode volume (right axis) as a function of the micropillar (without QD) edge length w.  }
	\label{fig:fig1}
\end{figure*}

As a starting point, we consider an empty cavity. Strong coupling with a single dot requires, first of all, a good confinement of the photon~\cite{Reitzenstein2010}, since the coupling between light and the emitter grows as the mode volume, defined below, decreases. This is, however, not enough, as the photon must also remain long enough in the cavity, which is measured by the quality factor, also defined below. The cavity we consider is a micropillar with a square cross section of width $w$, with a distributed Bragg reflector (DBR) at the bottom and at the top, as shown in Fig.~\ref{fig:fig1}(a). Each DBR contains 12 pairs of quarter-wave TiO$_2$ ($n=2.63$) and SiO$_2$ ($n=1.45$) layers, and the two mirrors are separated by a half-wave polystyrene spacer ($n=1.6$) of thickness $h_c$, in which the QD will later be placed, at the antinode of the cavity field. We first consider the cavity without it. 
 We characterize the fundamental cavity mode through its resonance energy $E_{\rm cavity}$ ($\lambda_{\rm cavity}$)
, Q factor, effective mode volume ($V$) and mode profile. Figure~\ref{fig:fig1} shows the results of 3D simulations of the empty (without QD) square micropillar; details of the simulation methods and parameters are provided in the supplementary information. We use the following definitions:
\begin{align}
Q=&\frac{\lambda_{\rm cavity}}{2\Delta \lambda}\,,\\
V=&\frac{\int \epsilon(\mathbf{r})|\mathbf{E}(\mathbf{r})|^2 d\mathbf{r}}{\epsilon(\mathbf{r}_0)|\mathbf{E}(\mathbf{r}_0)|^2}\,,
\end{align}
where $\lambda_{\rm cavity}-i\Delta\lambda$ is the complex resonance wavelength of the mode, and $\mathbf{r}_0$ is the center of the cavity (the position of the QD), where $\epsilon|\mathbf{E}|^2$ reaches its maximum.

As shown in Fig.~\ref{fig:fig1}(b), the cavity mode blue-shifts as the pillar becomes narrower, owing to the lateral confinement of the light.  For $w=4~\mu$m, the cavity mode lies at $E_{\rm cavity}=2.331192\,$eV ($\lambda_{\rm cavity}=531.849$~nm); including the background permittivity of the QD shifts it slightly to  $2.33118$~eV\,$ (531.8526$~nm). We note that the exciton energy is set by the size and the temperature of the dot, and is therefore known from experiment. The cavity is thus designed such that its mode is as close as possible to resonance with the exciton. 
Figure~\ref{fig:fig1}(c) shows the intensity profile $|\mathbf{E}_{\rm cavity}|^2$ of this mode in the $y$-$z$ plane through the pillar axis: the field is maximal at the center of the spacer, where the QD is placed, decays into the DBRs, and extends laterally over most of the pillar cross section. Figure~\ref{fig:fig1}(d) shows that the Q factor grows rapidly with $w$, from $2.4\times10^{3}$ at $w=1~\mu$m to $\sim10^{6}$ for $w\ge8~\mu$m, as lateral losses are suppressed and the mirror-limited value is approached, while the mode volume increases from $0.06~\mu$m$^3$ at $w=1~\mu$m to $7.0~\mu$m$^3$ at $w=12~\mu$m. For the $w=4~\mu$m pillar used in the rest of this work, we find $Q=2.14\times10^{5}$, $V=0.82~\mu$m$^3$, and effective refractive index of $n_{\rm eff}\approx1.71$. 
\subsection{Exciton state in QD}\label{sec:ExcQD}
Confining the photon improves the coupling between light and matter, but it is not always enough to bring the dressed photons into the quantum regime, which also requires that they interact strongly with each other. This is achieved by making the material excitations interact more strongly~\cite{Federolf_2026}, either with more nonlinear materials or by shaping the emitter~\cite{PhysRevB.105.085306,Rahmani2026}. In this section, we consider the second option, and confine the excitons in a quasi-zero-dimensional emitter. Since the emitter still hosts excitons, their mutual interaction is inversely proportional to the volume they share~\cite{Ciuti1998,Rahmani2026}, so that it grows with the confinement, and the polaritons inherit it through their excitonic part~\cite{Verger2006}. We assume a QD of cube form and edge size of $L=30$\,nm, and model the exciton resonance with a Lorentzian dispersive medium~\cite{Andreani2014}:
\begin{align}
\epsilon(\omega)
=&
\epsilon_b
+
\frac{1}{\epsilon_0}
\frac{\beta\,\omega_{\rm ex}^2}
{\omega_{\rm ex}^2-\omega^2+i2\omega/\tau_{\rm ex}}\,,
\label{eq:lorentz}\\
\beta=&\frac{e^2}{m_0\omega_{\rm ex}^2}\,\frac{f_{\rm ex}}{V_{\rm QD}}\,.
\end{align}
Here, $f_{\rm ex}$ is the oscillator strength of the exciton transition and $V_{\rm QD}=L^3$. Also, we define $e$ and
$m_0$ as the elementary charge and the free-electron mass, and $\beta$ is
the static polarizability per unit volume of the QD exciton. The background permittivity is the high-frequency value $\epsilon_b=4.3$ of CsPbBr$_3$~\cite{Zhu2024}. The dot is embedded in polystyrene ($n=1.6$). Equation~\eqref{eq:lorentz} contains the phenomenological rate $2/\tau_{ex}=\gamma_{nr}+2\gamma_\varphi$ and therefore represents only non-radiative population decay and pure dephasing (see below). 

In Eq.~\ref{eq:lorentz}, we assume  realistic values for the parameters. They include the exciton transition frequency $\omega_{\rm ex}$, oscillator strength $f_{\rm ex}$, and $\tau_{\rm ex}$. Below we explain how to obtain relevant numerical values of these parameters using available theoretical analysis and experimental results. For halide perovskite QDs in the weak-confinement regime, the exciton
wavefunction can be written as
$\mathcal{F}(\mathbf{r}_e,\mathbf{r}_h)=\chi(\sigma_e,\sigma_h)\,\psi(\mathbf{r}_e,\mathbf{r}_h)$,
with
$\psi(\mathbf{r}_e,\mathbf{r}_h)=\Psi_{111}(\mathbf{R})\,
e^{-|\mathbf{r}_e-\mathbf{r}_h|/a_{\rm ex}}/\sqrt{\pi a_{\rm ex}^3}$.
Here, $\mathbf{R}=(m_e\mathbf{r}_e+m_h\mathbf{r}_h)/(m_e+m_h)$ is the exciton
center-of-mass coordinate, and $m_e$ and $m_h$ are the electron and hole
effective masses, respectively. We assume that the exciton is in the
center-of-mass ground state,
$\Psi_{111}(\mathbf{R})=(2/L)^{3/2}\cos(\pi R_x/L)\cos(\pi R_y/L)\cos(\pi R_z/L)$. The function $\chi(\sigma_e,\sigma_h)$ contains the information on the
electron and hole (pseudo) spins; it is discussed in detail in the Supporting
Information.  For $m_e\approx m_h$, we obtain~\cite{Andreani2014,Becker2018,Zhu2024}
\begin{align}
    E_{\rm ex}=\hbar\omega_{\rm ex}&=E_g+E_{\rm Rex}\left[\frac34\left(\frac{\pi a_{\rm ex}}{L}\right)^2-1\right],\\
\tau^{(r)}_{\rm ex}&=\frac{\pi^{7}}{512}\,\tau_0\,\frac{E_g}{E_{\rm ex}}\left(\frac{a_{\rm ex}}{L}\right)^{3}
\,\\
    f_{\rm ex}&=\frac23\,f_0\,\frac{512}{\pi^7}\left(\frac{L}{a_{\rm ex}}\right)^3,
\end{align}
where $a_{\rm ex}=a_0\,\epsilon_r/\mu_r$, with $a_0=0.0529\,$nm, is the exciton Bohr
radius , $E_{\rm Rex}=\frac{\hbar^2}{2\mu a_{\rm ex}^2}$  is the exciton Rydberg energy, and $\mu_r=\mu/m_0$, with
$\mu=m_em_h/(m_e+m_h)$ the reduced mass. $E_g$ is the band gap, for which we
take $E_g=2.361~\mathrm{eV}$, and for CsPbBr$_3$ we assume
$m_e\approx m_h=0.252\,m_0$. The parameter $\tau_0$ is defined in the
Supporting Information and depends on the QD geometry and on the Kane energy
$E_p$, and $f_0=E_p/E_{\rm ex}$. The picture provided in Eqs. (6) and (7) predicts $f_{\rm ex}\approx 500-1500$ and $\tau_{\rm ex}^{(r)}\approx 7-25\,$ps, depending on $E_p$ values. The question is whether these parameters agree with the available experimental results. To this end, we note that directly measuring $f_{\rm ex}$ from integrated absorption is almost impossible for a single quantum dot~\cite{Hvam2011}. However, one can estimate  $\tau_{\rm ex}^{(r)}$ using experimental data in which the photoluminescence (PL) decay of single dots is measured, provided the quantum yield is close to $1$. To our best knowledge, the best estimate of $\tau_{\rm ex}^{(r)}$ for QD of size 30\,nm is around $180\pm 40$\,ps~\cite{Zhu2024}, which contradicts Eq. (7). We attribute this to a centre-of-mass coherence volume smaller than the dot volume, $f_{\rm ex}\propto V_{\rm coh}$ rather than $\propto V_{\rm QD}$~\cite{Andreani2014,Hvam2011}. The same behaviour was established for large InGaAs dots, whose measured oscillator strength remained far below the weak-confinement prediction because the excitons are localized by disorder~\cite{Stobbe2010,Hvam2011}. Zhu \emph{et al.} likewise attribute the thermal quenching of the superradiant enhancement to disorder- and phonon-induced scattering~\cite{Zhu2024}. We now use the measured radiative lifetime, $\tau_{\rm ex}^{(r)}=180$\,ps, to determine $f_{\rm ex}$. To this end, we consider a single cubic QD (edge 30\,nm) embedded in a homogeneous polystyrene host and solve Maxwell's equations with the QD permittivity of Eq.~(\ref{eq:lorentz}). The calculation is performed in the limit $\tau_{\rm ex}\rightarrow\infty$, where non-radiative decay and dephasing do not contribute and the linewidth of the dot's scattering resonance equals the radiative rate $2/\tau_{\rm ex}^{(r)}$. Adjusting $f_{\rm ex}$ to reproduce $\tau_{\rm ex}^{(r)}=180$\,ps gives $f_{\rm ex}\approx 68$. We also confirm that the above analysis matches  $\tau_{\rm ex}^{(r)}=1/[n\,D^2 f_{\rm ex}\,\gamma_{\rm cl}]$ with $\gamma_{\rm cl}=\frac{e^2\omega^2}{6\pi\varepsilon_0 m_0c^3}$, which is based on Fermi's golden rule for a point dipole in a homogeneous dielectric medium~\cite{Andreani2014,Hvam2011}, corrected by the local-field factor $D$ of the quantum dot~\cite{Becker2018,Zhu2024}, which accounts for the dielectric screening of the optical field inside the dot~\cite{Becker2018,Zhu2024}. 
 The same relation is also contained in Eqs.~(6) and (7), since their product, $\tau_{\rm ex}^{(r)} f_{\rm ex}=\frac{2}{3}\tau_0 f_0 E_g/E_{\rm ex}$, does not depend on the size of the dot. The disagreement with experiment therefore comes from the oscillator strength of Eq.~(7), which assumes an exciton coherent over the whole dot, and not from the relation between $\tau_{\rm ex}^{(r)}$ and $f_{\rm ex}$.

When Eq.~\eqref{eq:lorentz} is used to describe the coupling between light and matter, the damping time $\tau_{\rm ex}$ does not include the radiative decay, which follows instead from Maxwell's equations~\cite{SAVONA1995733}. It rather collects all the other processes that spoil the coherence of the exciton, such as non-radiative decay, transfer of population out of the dipole coupled to the cavity, or pure dephasing. Of these processes, non-radiative decay is negligible in large CsPbBr$_3$ dots at cryogenic temperatures, since ensemble quantum yields projected above 90\% at 4\,K for 30\,nm dots~\cite{Zhu2024}, and of nearly 90\% at 80\,K, reaching about 97\% below 30\,K, for 16\,nm dots~\cite{Zaffalon2024}, imply that it alone would give $\tau_{\rm ex}\ge3$\,ns. The value of $\tau_{\rm ex}$ is therefore set by dephasing, whose magnitude has been measured in several ways. Photon-correlation Fourier spectroscopy of single CsPbBr$_3$ dots gives optical coherence times of up to $T_2=78$\,ps for $T_1=210$\,ps~\cite{Utzat2019}. Single-dot photon correlations further show that phonon-mediated relaxation within the bright triplet, at a rate of about $0.6$ of the radiative rate, alone limits the coherence to 0.6--0.8 of the transform limit at 4\,K~\cite{Sverko2026}. Smaller dots of about 10\,nm, with a lower quantum yield of 0.18, dephase considerably faster, with an instantaneous homogeneous linewidth of $250\pm50\,\mu$eV in addition to a spectral diffusion with a standard deviation of about $70\,\mu$eV~\cite{Said25}. We thus take $\tau_{\rm ex}=100$\,ps as our reference value, in line with the coherence measured on the best dots. With $1/T_2=1/(2\tau_{\rm ex}^{(r)})+1/\tau_{\rm ex}$ and $\tau_{\rm ex}^{(r)}=180$\,ps, this corresponds to $T_2\approx78$\,ps, i.e., to a homogeneous linewidth $2\hbar/T_2\approx16.8\,\mu$eV, in agreement with Ref.~\cite{Utzat2019}.

Another central parameter is the exciton--exciton interaction constant, which depends on the spin configuration of the two excitons. For two excitons in the center-of-mass ground state in the weak-confinement regime, we obtain (see the Supplementary Information)
\begin{align}\label{eq:Uxx}
    U_{\rm ex\text{-}ex}=\frac{(1+\eta_1)\,V_D-2\eta_2\,V_{\rm EX}}{1+\eta_1-2\eta_2\,S}\,,
\end{align}
where the pseudospin factors $(\eta_1,\eta_2)$ are given in Table~\ref{tab:Uxx}, and the direct and exchange Coulomb interactions are
\begin{align}
V_D&=\frac{e^2}{4\pi\epsilon_0\epsilon_r}\int|\psi(\mathbf r_{e_1},\mathbf r_{h_1})|^2\,|\psi(\mathbf r_{e_2},\mathbf r_{h_2})|^2\left[\frac{1}{r_{e_1e_2}}+\frac{1}{r_{h_1h_2}}-\frac{1}{r_{e_1h_2}}-\frac{1}{r_{e_2h_1}}\right]d\mathbf r_{e_1}\,d\mathbf r_{e_2}\,d\mathbf r_{h_1}\,d\mathbf r_{h_2}\,,\\
V_{\rm EX}&=\frac{e^2}{4\pi\epsilon_0\epsilon_r}\int\psi(\mathbf r_{e_1},\mathbf r_{h_1})\,\psi(\mathbf r_{e_2},\mathbf r_{h_2})\,\psi^*(\mathbf r_{e_2},\mathbf r_{h_1})\,\psi^*(\mathbf r_{e_1},\mathbf r_{h_2})\left[\frac{1}{r_{e_1e_2}}+\frac{1}{r_{h_1h_2}}-\frac{1}{r_{e_1h_2}}-\frac{1}{r_{e_2h_1}}\right]d\mathbf r_{e_1}\,d\mathbf r_{e_2}\,d\mathbf r_{h_1}\,d\mathbf r_{h_2}\,,
\end{align}
with $r_{ij}=|\mathbf r_i-\mathbf r_j|$, while
\begin{align}
S=\int\psi(\mathbf r_{e_1},\mathbf r_{h_1})\,\psi(\mathbf r_{e_2},\mathbf r_{h_2})\,\psi^*(\mathbf r_{e_2},\mathbf r_{h_1})\,\psi^*(\mathbf r_{e_1},\mathbf r_{h_2})\,d\mathbf r_{e_1}\,d\mathbf r_{e_2}\,d\mathbf r_{h_1}\,d\mathbf r_{h_2}
\end{align}
is the exchange overlap integral.
\begin{table}[t]
\centering
\caption{Exciton--exciton interaction energy for the four combinations of
the pseudospin factors $(\eta_1,\eta_2)$.}
\label{tab:Uxx}
\renewcommand{\arraystretch}{2}
\begin{tabular}{ccccc}
\toprule
$(\eta_1,\eta_2)$ & $(1,1)$ & $(0,\tfrac12)$ & $(1,\tfrac12)$ & $(0,0)$\\
\midrule
$U_{\mathrm{ex\text{-}ex}}$ &
$\dfrac{V_D-V_{\mathrm{EX}}}{1-S}$ &
$\dfrac{V_D-V_{\mathrm{EX}}}{1-S}$ &
$\dfrac{2V_D-V_{\mathrm{EX}}}{2-S}$ &
$V_D$\\
\bottomrule
\end{tabular}
\end{table}
In the weak-confinement regime, $S$ and $V_{\rm EX}$ have analytical expressions. For $m_e=m_h$, the electron and hole densities coincide, so that $V_D=0$, and
\begin{align}
    V_{\rm EX}&\approx-92\,E_{\rm Rex}\Big(\frac{a_{\rm ex}}{L}\Big)^3\exp\Big[-28.49\Big(\frac{a_{\rm ex}}{L}\Big)^2\Big]\,,\\
    S&\approx175\,\Big(\frac{a_{\rm ex}}{L}\Big)^3\exp\Big[-28.49\Big(\frac{a_{\rm ex}}{L}\Big)^2\Big]\,.
\end{align}
For $L=30$\,nm, this gives $U_{\rm ex\text{-}ex}\approx2.6$\,meV for two co-circular excitons and $1.2$\,meV for two identical linearly polarized ones, while two cross-circular excitons do not interact, since $V_D=0$.
%

\subsection{Polaritonic Modes of a Single Perovskite QD}\label{sec:polarQD}
We now turn to the strong coupling between the mode of the $4\,\mu$m micropillar and the cubic dot placed at its antinode. We describe the exciton through its polarization $\mathbf{P}$, confined to the QD volume $V_{\rm QD}$ and described by a Lorentz oscillator with oscillator strength $f_{\rm ex}=68$ and coherence time $\tau_{\rm ex}=100$~ps, in Maxwell's equations, whose solutions provide the polariton modes, valid in both the classical and the quantum regimes. 
The exciton
resonance energy is $E_{\rm ex}=\hbar\omega_{\rm ex}= 2.3312~\rm eV$ (corresponding to $\lambda_{ex}=531.8526\,$nm). The  polarization field induced by the exciton reads
\begin{align}
\mathbf{P}
=
\frac{\beta\,\omega_{\rm ex}^2}
{\omega_{\rm ex}^2-\omega^2+i2\omega/\tau_{\rm ex}}\,
\mathbf{E}\,.
\label{eq:P}
\end{align}
%


\begin{table}[h]
\centering
\caption{Polariton modes of the 4\,$\mu$m micropillar with a single CsPbBr$_3$ QD.}
\label{tab:polaritons}
\begin{tabular}{lccccc}
\toprule
Mode & $E$ (eV) & $\hbar\gamma$ ($\mu$eV) & $\tau$ (ps) &  $|C|^2$ & $|X|^2$ \\
\midrule
P$_1$ & 2.33110 & 19.63 & 33.53 &  0.505 & 0.494 \\
P$_2$ & 2.33123 & 19.62 & 33.55 &   0.424 & 0.575 \\
\bottomrule
\end{tabular}
\end{table}

\begin{figure*}[tbp]
	\centering
	\includegraphics[width=0.9\linewidth]{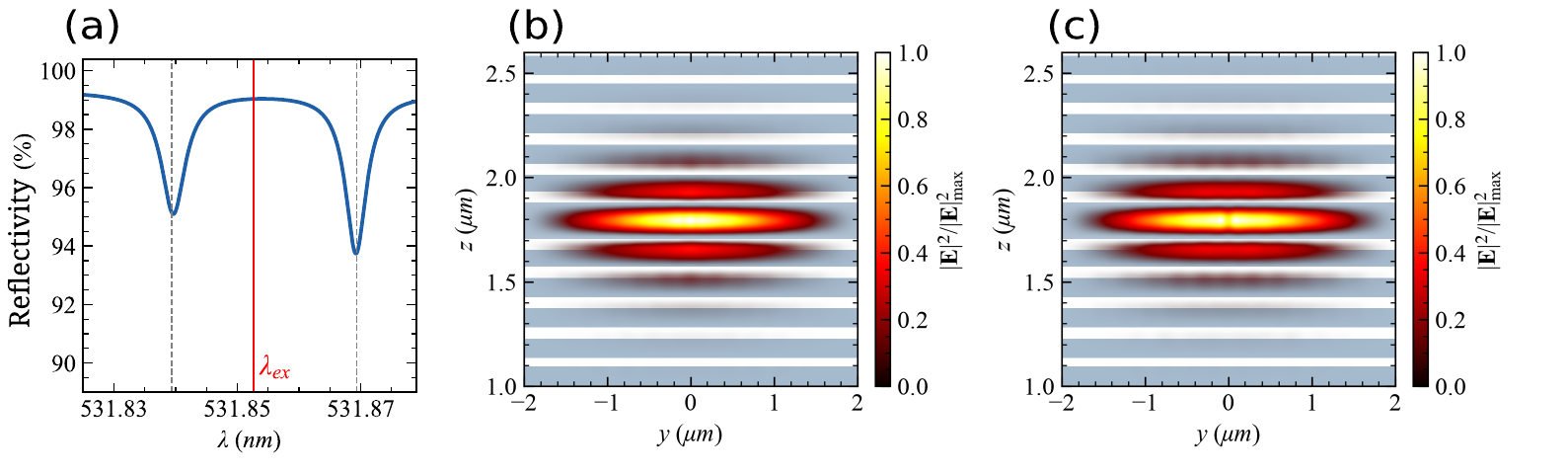}
	\caption{(a) Reflectivity spectrum of the micropillar including a QD computed at normal incidence.  (b-c) Mode electric field profiles of  polariton modes $P_1$ and $P_2$.}
	\label{fig:fig2}
\end{figure*}

Our 3D simulation results are summarized in Table~\ref{tab:polaritons}. We find two polariton modes with complex eigenwavelengths $\lambda_{\rm P1}=531.869372-0.00223939142\,i$~nm and $\lambda_{\rm P2}=531.839344-0.00223757088\,i$~nm. This picture is confirmed by the reflectivity spectrum of the structure, shown in Fig.~\ref{fig:fig2}(a), where each dip corresponds to one polariton mode. The red vertical line marks the exciton resonance, to which the cavity mode is tuned. Figure~\ref{fig:fig2}(b) and (c) show the mode profiles of the two polaritons. Away from the QD, both profiles closely follow the field distribution of the bare cavity mode. In the dot itself, a local-field effect is expected, with the field either focused into or pushed out of the QD region. 
It is useful to consider the excitonic and photonic fractions of each polariton, which can be obtained from its own field. We use the following equations (see the Supporting Information for more details):
\begin{align}
    \frac{C_i}{X_i}=\frac{2\zeta_i(E_{\rm ex}-E_{\rm P_i})}{E_R}\,,\\
|C_i|^2+|X_i|^2=1\,.
\end{align}
Where we define $\zeta_i = \left[\frac{\int_V \epsilon(\mathbf{r})|\mathbf{E}_i (\mathbf{r})|^2\,d\mathbf{r}}{\int_{\rm QD} \epsilon(\mathbf{r})|\mathbf{E}_i(\mathbf{r})|^2\,d\mathbf{r}}\right]^{1/2}$, $i\in\{\rm P_1,P_2\}$, and $E_R=E_{\rm ex}\sqrt{\frac{\beta}{\epsilon_0\epsilon_b}}$. For our  parameters $E_R\approx28.4~\rm meV$. We also find $\zeta_{\rm P_1}=195.2$ and $\zeta_{\rm P_2}=209.1$.


 %
 
%
\begin{figure*}[t]
	\centering
	\includegraphics[width=1\linewidth]{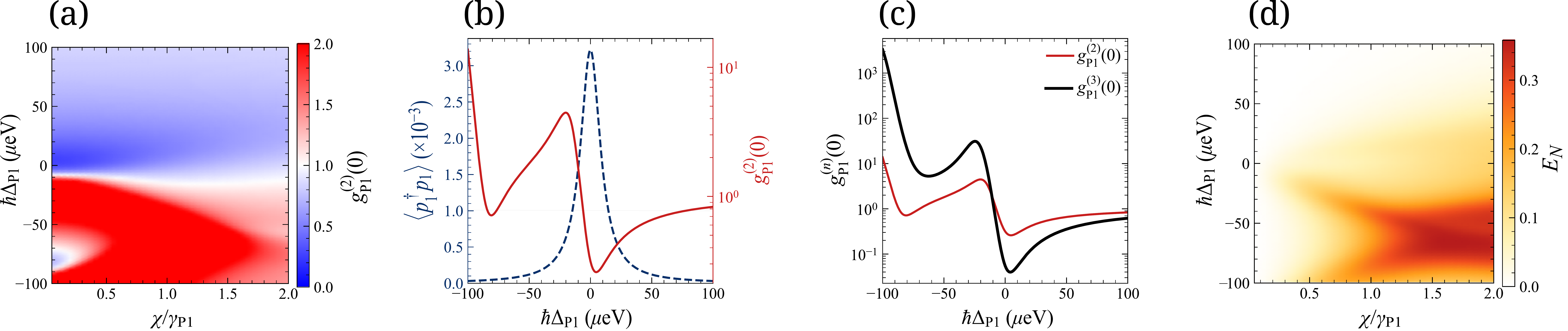}
	\caption{(a) Second-order correlation function of the lower polariton as a function of driving rate and detuning. Blue regions indicate antibunching and red regions bunching.
(b) Lower-polariton population (dashed line, left axis) and second-order correlation function
(solid line, right axis) as a function of detuning for a weak driving with $\chi=0.04\,\gamma_{\rm P_1}$. (c) Second-order (solid-red line) and third-order (black-thick line) correlation functions of the lower
polariton as a function of detuning, in the weak driving limit ($\chi=0.04\,\gamma_{\rm P_1}$).
(d) Logarithmic negativity between the lower and upper polaritons as a function of driving rate
and detuning. In all panels $U_{\rm ex-ex}=1.2\,$meV is assumed.}
	\label{fig:fig3}
\end{figure*}

\subsection{Quantum regime}\label{sec:QunReg}
%
The analysis so far provides the parameters of the polaritons. This brings up the question of whether the quantum regime discussed in the Introduction can be reached with such polaritons. To this end, we turn to the master equation in the polariton picture~\cite{Rahmani2026}, assuming that the decoherence is dominated by the losses of the polaritons, which reads
\begin{equation}
\partial_t\rho = -\frac{i}{\hbar}[H,\rho]+\sum_{j=1,2}\gamma_{{\rm P}_j}\,\mathcal{D}[p_j]\rho\,,
\label{eq:ME_pol}
\end{equation}
with $\mathcal{D}[c]\rho=c\rho c^\dagger-\tfrac12 c^\dagger c\rho-\tfrac12\rho c^\dagger c$ and $p_j$ the annihilation operator of the polariton ${\rm P}_j$. In the ${\rm P}_1$--${\rm P}_2$ polariton picture, the Hamiltonian, including the mixing terms, reads
\begin{equation}\label{Eq:polarHam}
\begin{aligned}
\frac{H}{\hbar}={}&\sum_{j=1,2}\Big[\Delta_{{\rm P}_j}\,p_j^\dagger p_j+\chi\,C_{{\rm P}_j}\big(p_j^\dagger+p_j\big)\Big]\\
&+\frac{U_{\rm ex\text{-}ex}}{\hbar}\Big[\frac{|X_{{\rm P}_1}|^4}{2}p_1^{\dagger2}p_1^2
+\frac{|X_{{\rm P}_2}|^4}{2}p_2^{\dagger2}p_2^2+2|X_{{\rm P}_1}|^2|X_{{\rm P}_2}|^2\,p_1^\dagger p_1\,p_2^\dagger p_2\\
&\qquad\quad+\Big(X_{{\rm P}_1}^3X_{{\rm P}_2}\,p_1^{\dagger2}p_1p_2+X_{{\rm P}_1}X_{{\rm P}_2}^3\,p_1^\dagger p_2^\dagger p_2^2
+\tfrac12X_{{\rm P}_1}^2X_{{\rm P}_2}^2\,p_1^{\dagger2}p_2^2+{\rm h.c.}\Big)\Big],
\end{aligned}
\end{equation}
where $\chi$ is the driving rate of the coherent pump, proportional to the amplitude of the laser, which couples to the photonic part of each polariton, and $\hbar\Delta_{{\rm P}_j}=E_{{\rm P}_j}-\hbar\omega_{\rm p}$ is the detuning of the polariton ${\rm P}_j$ from the frequency $\omega_{\rm p}$ of the laser.%

Before we turn to the numerical results, it is instructive to interpret the nonlinear part of Eq.~\eqref{Eq:polarHam}, which contains three types of terms. The first, and the best known, is the self-interaction $\propto p_j^{\dagger2}p_j^2$, by which the energy of the polariton ${\rm P}_j$ depends on its own population. This is the only nonlinearity retained in the usual lower-polariton model, which is valid when the upper polariton can be neglected. The second is the cross-interaction $\propto p_j^\dagger p_j\,p_k^\dagger p_k$ with $j\neq k$, by which the energy of ${\rm P}_j$ depends on the population of ${\rm P}_k$, similarly to what is known in nonlinear optics as the cross-Kerr interaction. The third type, in the round brackets, transfers polaritons from one branch to the other, as $p_1^{\dagger2}p_2^2$ which turns two ${\rm P}_2$ polaritons into two ${\rm P}_1$ polaritons, and back. All these terms matter here, since the confinement of the exciton makes $U_{\rm ex\text{-}ex}$ much larger than the splitting between ${\rm P}_1$ and ${\rm P}_2$, and together they provide the quantum regime that we now discuss.

One signature of the quantum regime, in the sense discussed in the Introduction, is the polariton antibunching, which is usually characterized by the second-order correlation function at zero delay, $g^{(2)}_{{\rm P}_j}(0)=\langle p_j^{\dagger2}p_j^2\rangle/\langle p_j^\dagger p_j\rangle^2$, of a given polariton branch. We focus on the lower polariton, although the upper one can be considered in the same fashion. Figure~\ref{fig:fig3}(a) shows $g^{(2)}_{{\rm P}_1}(0)$ as a function of the driving rate and of the detuning. Antibunching, with $g^{(2)}_{{\rm P}_1}(0)<1$, occurs for positive detuning, and blockade, in the sense of a single-photon source with $g^{(2)}_{{\rm P}_1}(0)<0.5$, can appear near zero detuning. A small region of antibunching is also obtained at large negative detuning, but only at weak driving. These features follow from the energy levels. The first photon of the laser creates a ${\rm P}_1$ polariton, and the second one a two-polariton state. Since two excitons in the dot cost $U_{\rm ex\text{-}ex}$, much more than the splitting of the polaritons, the interaction shifts this state above $2E_{{\rm P}_1}$. At resonance with ${\rm P}_1$, the second photon thus misses it, which gives rise to the blockade. At positive detuning, the two-polariton state is always missed by more than the one-polariton state, hence antibunching on this whole side. At negative detuning, two photons can instead reach a two-polariton state together, which gives bunching, while between the two such states, the two paths to the state $|20\rangle$ interfere destructively, which opens the small island of antibunching. A cut of the map at $\chi=0.04\gamma_{{\rm P}_1}$ is shown in Fig.~\ref{fig:fig3}(b), together with the occupation of the polaritons. The blockade does not occur where the polaritons are dim, but precisely at the peak of their occupation.

The blockade is, however, not perfect, since $g^{(2)}_{{\rm P}_1}(0)$ is small but not zero. This leaves room for three polaritons to come together even when two are suppressed~\cite{khalid24a}. We thus turn to the third-order correlation function $g^{(3)}_{{\rm P}_1}(0)=\langle p_1^{\dagger3}p_1^{3}\rangle/\langle p_1^\dagger p_1\rangle^{3}$, shown in Fig.~\ref{fig:fig3}(c). At the blockade, $g^{(3)}_{{\rm P}_1}(0)$ is even smaller than $[g^{(2)}_{{\rm P}_1}(0)]^2$, so that three polaritons are more strongly suppressed than two. This is not the case for the island at negative detuning, where $g^{(3)}_{{\rm P}_1}(0)$ is strongly bunched, which shows that the island is not a blockade. Interestingly, close to the lower two-polariton resonance, $g^{(2)}_{{\rm P}_1}(0)>1$ while $g^{(3)}_{{\rm P}_1}(0)<1$, so that two polaritons come together while a third one is blocked. This is the two-photon blockade~\cite{hamsen17a}, here with polaritons.

Finally, we consider the entanglement between the two polaritons. Since the steady state is mixed, we quantify it with the logarithmic negativity~\cite{Vidal2002}, $E_N=\log_2\big\|\rho^{T_{{\rm P}_2}}\big\|_1$, where $\rho^{T_{{\rm P}_2}}$ is the partial transpose of the steady-state density matrix with respect to ${\rm P}_2$ and $\|\cdot\|_1$ is the trace norm. A nonzero $E_N$ is a sufficient condition for entanglement. Its map is shown in Fig.~\ref{fig:fig3}(d). The negativity is largest where the polaritons are bunched, and indeed both effects have the same origin. The interaction mixes the states $|20\rangle$, $|11\rangle$ and $|02\rangle$ into two-polariton states that share their excitation between ${\rm P}_1$ and ${\rm P}_2$, so that exciting them both entangles the polaritons and makes them bunch. The negativity reaches its maximum, $E_N\approx0.36$, for $\chi\approx1.65\gamma_{{\rm P}_1}$, where the mean occupation of each polariton is about one. At weaker driving, the two-polariton states are hardly excited, whereas at stronger driving, many more states are populated and the steady state becomes more mixed, which reduces the entanglement.
\section{Conclusion}\label{sec:concl}
%

We have studied the quantum regime of exciton--polaritons in a single perovskite quantum dot in a dielectric microcavity, whereby both the photon, by the micropillar, and the exciton, by the dot, are confined. Our findings come with several conclusions. One is that, with full three-dimensional simulations and parameters of the state-of-the-art quantum dots, the Rabi splitting is almost an order of magnitude larger than the polariton linewidths, so that dressed photons exist in this zero-dimensional system. A related conclusion is that the confinement of the exciton allows these dressed photons to interact strongly, and thus to enter the quantum regime, with a polariton blockade that brings $g^{(2)}_{{\rm P}_1}(0)$ down to about $0.3$, while higher-order correlations are suppressed even more strongly. The same interaction, for a driving rate comparable to the polariton linewidth, also entangles the two polariton modes. A single dot thus provides a nonlinearity at the level of single quanta, which optical quantum computing otherwise obtains only at the cost of many ancillary modes and measurements~\cite{Knill2001,Kok2007}. The main limitation, however, comes from the coherence of the exciton, since shorter coherence times broaden the polaritons and weaken the blockade, while the strong coupling survives as long as the exciton linewidth remains well below the Rabi splitting. Spectral diffusion, by moving the exciton over a range comparable to this splitting, would instead wash out both effects, and must therefore be kept small.
\section*{Acknowledgments}

AR and MM acknowledge funding from the European Union’s Horizon Europe research and innovation programme under grant agreements No. ID 101115575 (Q-ONE). ID 101130384 (QUONDENSATE) and ID 101130304 (PolArt). The C4QEC project is carried out within the IRAP of the Foundation for Polish Science co-financed by the European Union. AR and MM thank Dogyun Ko for useful discussion.

\printbibliography

\end{document}